\documentclass[a4paper,fleqn]{cas-sc}

\usepackage[authoryear,longnamesfirst]{natbib}
\usepackage{tikz}
\usepackage{fullpage}
\usetikzlibrary{backgrounds}
\usepackage{mathtools}
\usepackage{amssymb}
\usepackage{amsmath}
\usepackage{amsthm}
\newtheorem{theorem}{Theorem}

\newtheorem{lemma}[theorem]{Lemma}

\newtheorem{proposition}[theorem]{Proposition}
\usepackage{graphicx}
\usepackage{float}
\usepackage{graphicx}
\usepackage{caption}
\usepackage{subfigure}

\newcommand{\abs}[1]{\left| #1 \right|}
\newcommand{\paren}[1]{\left( #1 \right)}

\def\tsc#1{\csdef{#1}{\textsc{\lowercase{#1}}\xspace}}
\tsc{WGM}
\tsc{QE}

\begin{document}
\let\WriteBookmarks\relax
\def\floatpagepagefraction{1}
\def\textpagefraction{.001}

\shorttitle{Optimizing a Vertical Trunk-and-Feeder Network: Cost-Sharing, Pareto Trade-Offs, and Fast Approximation}    

\shortauthors{S. Guan et al.}  

\title [mode = title]{Optimizing a Vertical Trunk-and-Feeder Network: Cost-Sharing, Pareto Trade-Offs, and Fast Approximation}  

\author[1]{Summer Guan}
\ead{}
\credit{Data curation, Formal analysis, Investigation, Methodology, Software, Visualization, Validation,  Writing – original draft}

\affiliation[1]{organization={Round Rock High School},
            city={Round Rock},
            state={TX},
            country={USA}}

\author[2]{Graham Zug}
\ead{}
\credit{Conceptualization, Data curation, Formal analysis, Investigation, Methodology, Validation, Software, Visualization, Writing – original draft}

\affiliation[2]{organization={University of Pittsburgh},
            city={Pittsburgh},
            state={PA},
            country={USA}}

\author[3]{Arjun Chandrasekhar}[orcid=0000-0003-2842-2902]
\cormark[3]
\ead{}
\credit{Conceptualization, Investigation, Methodology, Project administration, Supervision, Writing - Review & Editing}

\affiliation[3]{organization={Southwestern University},
            city={Georgetown},
            state={TX},
            country={USA}}

\cortext[3]{Corresponding author}

\begin{abstract}
We analyze a vertical trunk-and-feeder network balancing construction cost against travel distance from $n$ feeders to a hub. Cost-sharing across multiple feeders creates a non-trivial Pareto trade-off that vanishes for a single feeder. We present an algorithm that uses feeder thresholds to partition the domain into $O(n)$ convex intervals and applies repeated binary search to find a solution in $O(n \log n)$ time for a fixed error tolerance and coordinate scale.
\end{abstract}


\begin{highlights}
\item Formulates a vertical trunk-and-feeder network optimization problem
\item Characterizes supported Pareto-optimal networks balancing construction and travel costs
\item Shows how cost-sharing across feeders unlocks non-trivial shared trunk solutions
\item Develops an interval-decomposition and binary-search approximation method
\item Proves log-linear runtime in feeder count and logarithmic scaling in tolerance
\end{highlights}

\begin{keywords}
Multicriteria optimization \sep Transportation Networks \sep Graph theory \sep Pareto efficiency
\end{keywords}

\maketitle

\section{Introduction}
The design of efficient public transit infrastructure requires balancing two conflicting objectives: minimizing initial construction costs for operators and minimizing travel times for commuters. This challenge is widely studied as the Transit Route Network Design Problem (TRNDP). Our work addresses this trade-off from a structural standpoint, departing from existing literature in three key ways. First, because discrete routing optimization is generally NP-hard, existing algorithms must choose between slow, exact solvers, such as Gurobi and CPLEX~\citep{Gaoetal2026}, or fast heuristics, such as genetic algorithms, that offer no guarantee of finding the true global minimum~\citep{Nayeemetal2014}. By exploiting the structure of our single-trunk geometry, we present an algorithm guaranteed to find a solution within an additive error tolerance $\epsilon > 0$ of the global minimum in $O\bigl(|S|\log\bigl(|S| y_{\max} / \epsilon\bigr)\bigr)$ time (linearithmic in the feeder set size $|S|$ for fixed $\epsilon$ and maximum vertical coordinate $y_{\max}$). Second, unlike traditional routing models that design complex, web-like grids of multiple intersecting transit lines extending in any direction \citep{Aldous2019}, our model restricts the shared trunk to a single vertical segment—where sharing trunk cost across feeders prevents naive per-feeder optimization from collapsing to a zero-trunk star layout and enables exact analytical characterization of connection thresholds. Finally, real-world transit optimization is complicated by scheduling, transfer wait times, vehicle capacities, and transit frequencies \citep{Guihaire2008}. Our model strips away these operational layers to focus purely on physical infrastructure costs and direct travel distances, treating the system as a static geometric network so we can isolate the underlying mathematical structure.

In this paper, we formulate the vertical trunk-and-feeder network design problem, examine how cost-sharing across feeders shapes trunk incentives rather than collapsing to a trivial star layout, derive individual feeder connection thresholds, and establish the correctness, $\epsilon$-approximation guarantee, and runtime of our threshold-based binary search algorithm.

\section{The Problem}

\begin{figure}
	\centering
	\includegraphics[width=\columnwidth]{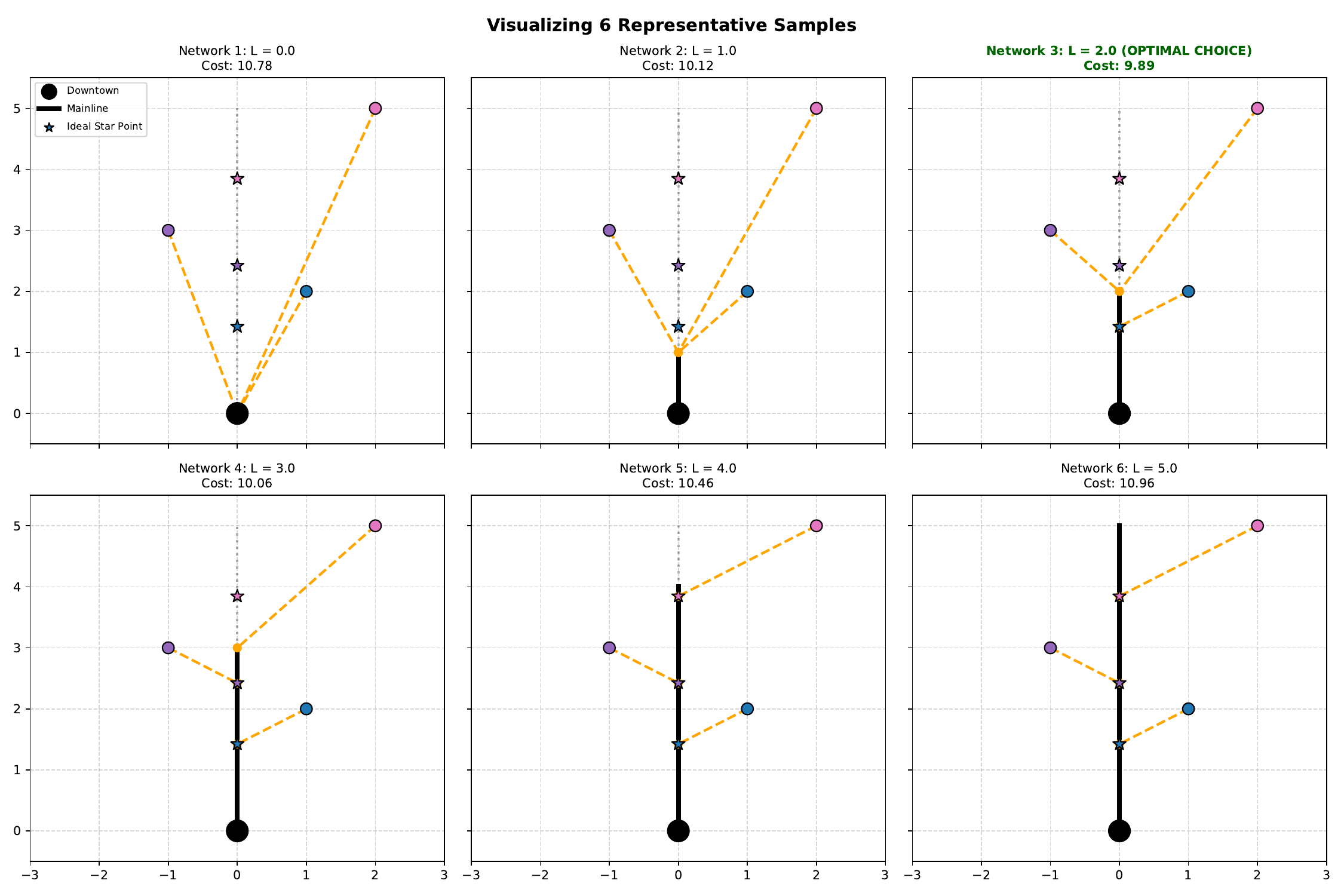}
    \caption{Six representative candidate networks for varying trunk lengths $L = 0$ to $5$, with total cost minimized at $L = 2.0$. Star points represent where each feeder would ideally connect on an unbounded trunk.}
    \label{FIG:length-input}
\end{figure}

Let $S = \{s_1, s_2, \dots, s_n\}$ be a set of $n$ ``feeders'' (intuitively, outlying suburbs) with all $s_i \in \{(x, y) \in \mathbb{R}^2 \mid y \geq 0\}$. The point $p_0 = (0,0)$ serves as the ``hub'' (or downtown terminal). A vertical trunk, $M$, can be built extending from $p_0$ to any point $(0,L)$ with $L \geq 0$. More formally, we consider $M$ to be the locus of the line segment from $(0,0)$ to $(0,L)$. Each feeder $s_i \in S$ must be connected to a point on the trunk, where ``connected'' means that a straight line segment is drawn from $s_i$ to some point $r_i \in M$.\footnote{We may also say that we are ``connecting'' $s_i$ to $r_{i,y}$ (or simply $r_y$ when referring to a generic feeder $s$) with $0 \leq r_{i,y} \leq L$ to mean connecting $s_i$ to $(0, r_{i,y})$.} Our goal is to determine the trunk length and feeder connection points along this trunk (Figure~\ref{FIG:length-input}).

\subsection{Some useful functions}
Connecting $s$ to a point in $M$ allows us to define the travel distance between $s$ and the hub $p_0$. If $s$ is connected to the trunk at $r$, the travel distance from $s$ to $p_0$, $d(s, r)$, is defined as:

\[d(s, r) = l(s, r) + r_{y}\]

\noindent where

\[l(s, r) = \sqrt{(r_{x} - s_{x})^2 + (r_{y} - s_{y})^2} \]

In other words, $d(s, r)$ is the sum of the length of the feeder segment connecting $s$ to $r \in M$ and the distance along the trunk between $r$ and $p_0$. It represents the length of the shortest path from the feeder to the hub.

Let $S' = \{(s_1, r_1), (s_2, r_2), \dots, (s_n, r_n)\}$ be a given set of feeder segments that connects every element of $S$ to the trunk. The \textbf{distance cost} of the network is:

\[D(S') = \sum_{(s_i, r_i) \in S'} d(s_i, r_i)\]

\noindent and the \textbf{wiring cost} of the system (which includes the length of the trunk) is:

\[W(S') = L + \sum_{(s_i, r_i) \in S'} l(s_i, r_i)\]

\subsection{The Objective Function}
We are trying to answer the following question: given $S$, how do we simultaneously minimize wiring cost $W(S')$ and travel distance $D(S')$? Because improving one objective typically worsens the other, no single network dominates all others; instead, we seek \emph{Pareto-optimal} designs in which neither cost can be improved without degrading the other. Similar cost--distance Pareto trade-offs arise across spatial transport networks, from engineered transit systems to biological branching architectures such as neural arbors and plant root systems \citep{chandrasekhar2019neural,chandrasekhar2022mathematical,altman2026gottfried}.

To study this bi-objective trade-off, we use weighted-sum scalarization with a weighting parameter $\alpha \in [0,1]$ \citep{da1967constrained}. Varying $\alpha$ identifies supported Pareto-optimal designs, allowing us to characterize the trade-offs selected by different relative priorities on wiring cost and travel distance. Given $\alpha \in [0, 1]$ and $S$, we seek to choose a trunk length $L \geq 0$ and connection set $S'$ that minimize:

\[C = \alpha \cdot W(S') + (1 - \alpha) \cdot D(S') = \alpha L + \sum_{(s_i, r_i) \in S'} \bigl((1 - \alpha)d(s_i, r_i) + \alpha l(s_i, r_i)\bigr)\]

\noindent subject to:

\begin{gather*}
0 \leq r_{i,y} \leq L \quad \text{for each } (s_i, r_i) \in S', \\
r_{i,x} = 0 \quad \text{for each } (s_i, r_i) \in S'.
\end{gather*}

\begin{figure}
	\centering
	\includegraphics[width=\columnwidth]{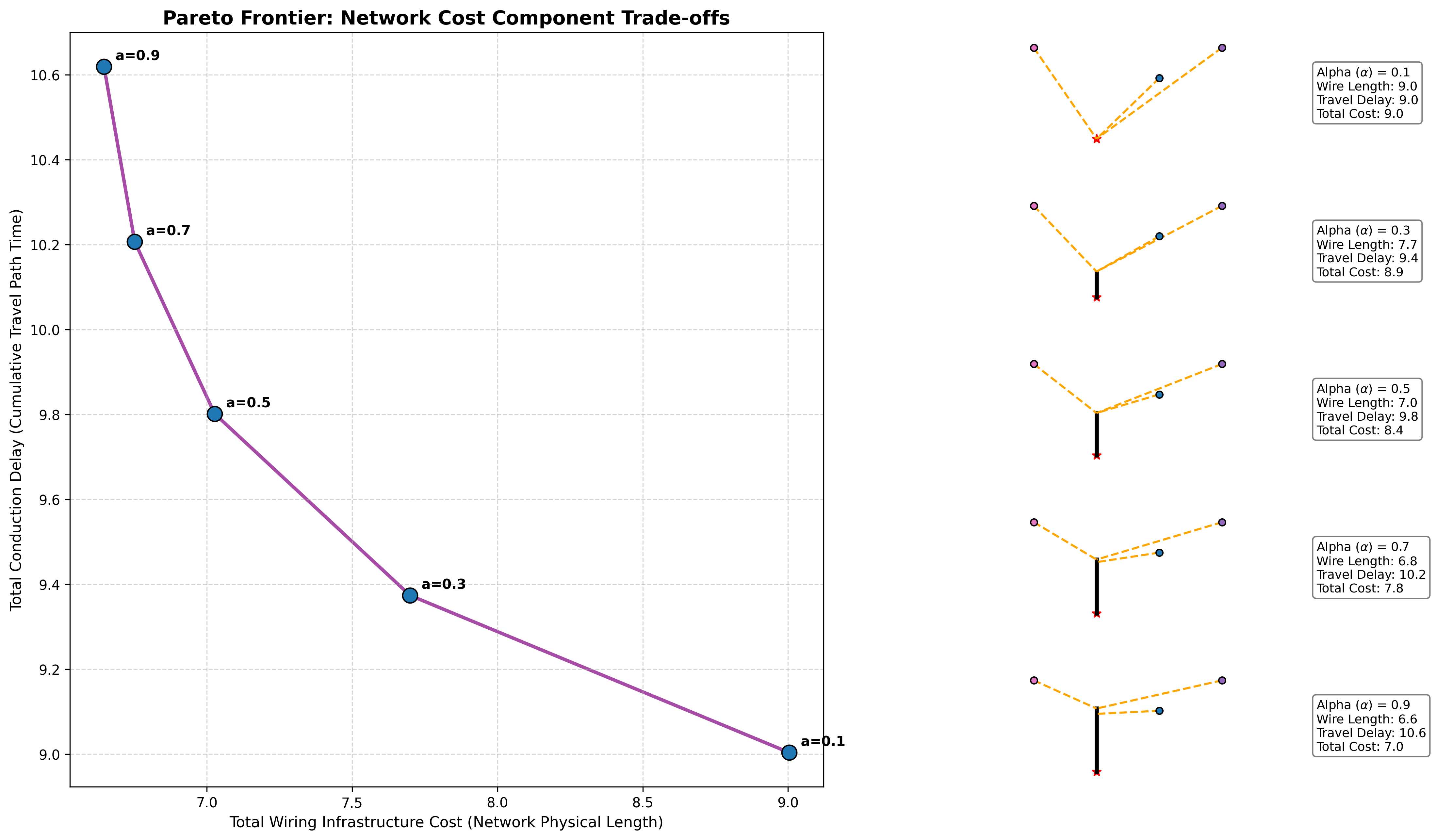}
    \caption{Supported Pareto frontier of wiring cost versus total travel distance as the weighting parameter $\alpha$ varies from $0.1$ to $0.9$, with the corresponding optimal network layouts (right) showing the trunk lengthening as $\alpha$ decreases and travel distance is prioritized over wiring cost.}
    \label{FIG:alpha-input}
\end{figure}

Here, $\alpha \in [0, 1]$ represents the weight placed on wiring cost relative to travel distance: $\alpha = 0$ corresponds to minimizing travel distance alone, $\alpha = 1$ corresponds to minimizing wiring cost alone, and $0 < \alpha < 1$ balances both objectives (Figure~\ref{FIG:alpha-input}).

\subsection{The Naive Star Collapse and Cost-Sharing Resolution}
\begin{figure}
    \centering
    \includegraphics[width=\linewidth]{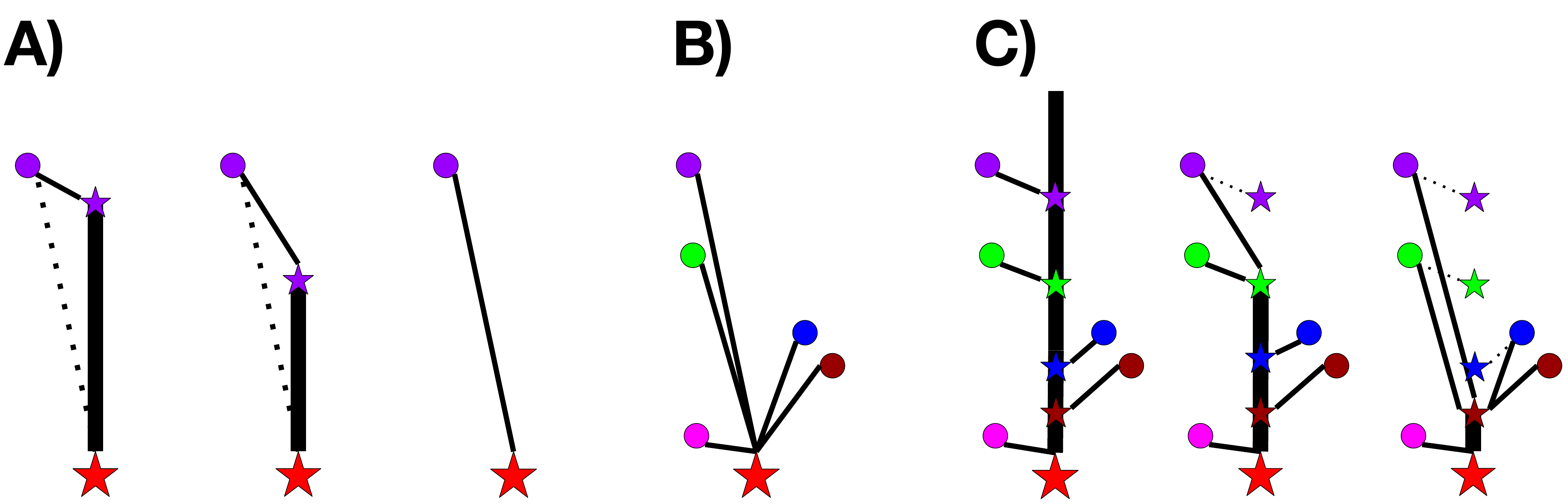}
    \caption{\textbf{A naive solution to designing an optimal trunk-and-feeder network.} (A) For a single feeder ($n = 1$), the triangle inequality favors connecting directly to the hub ($L^* = 0$) over any positive trunk. (B) Optimizing each feeder independently collapses the Pareto frontier into a single star network ($L = 0$). (C) Subsidizing the trunk length cost $\alpha L$ allows each feeder to reveal its preferred connection height along a shared trunk. Across multiple feeders ($n \geq 2$), sharing $\alpha L$ can unlock interior optimal solutions with $L^* > 0$.}
    \label{fig:naive-solution}
\end{figure}

To appreciate the central tension in optimizing $L$ and $S'$ jointly, consider first a single feeder ($n = 1$). If a single feeder connects to any point $r = (0, r_y)$ with $r_y > 0$, it pays both its feeder segment $l(s_1, r)$ and the full trunk construction cost $\alpha r_y$ (plus travel distance $r_y$). By the triangle inequality, connecting directly to the hub ($L^* = 0$, $r_1 = p_0$) strictly dominates any positive trunk length for every $\alpha > 0$ (Figure~\ref{fig:naive-solution}A). Consequently, a naive decentralized approach that optimizes each feeder independently—without sharing trunk costs across feeders—collapses the Pareto frontier to a single hub-and-spoke ``star'' network ($L = 0$) in which every feeder connects directly to $p_0$ (Figure~\ref{fig:naive-solution}B).

By contrast, suppose the trunk cost $\alpha L$ were removed on an unbounded vertical axis. Without a shared trunk cost coupling the feeders' choices through a common length $L$, each feeder would simply pick its own preferred connection height along the vertical axis, trading off feeder detour against vertical travel (Figure~\ref{fig:naive-solution}C). In the joint multi-feeder problem ($n \geq 2$), all feeders share a single trunk of length $L$ with common cost $\alpha L$. This shared trunk couples the feeders' decisions through $L$: when multiple feeders can save enough on feeder and travel lengths to offset the shared trunk cost $\alpha L$, interior Pareto-optimal solutions with $L^* > 0$ emerge. We therefore begin in Section~\ref{sec:individual} by characterizing each feeder's preferred connection point on an unbounded trunk before coupling their choices through the shared trunk cost.

\section{The Optimal Point on the Trunk for Individual Feeders}
\label{sec:individual}

To understand how feeders respond to a shared trunk, we first analyze a single feeder $s$ on an unbounded vertical axis without charging it for trunk construction along that axis. We begin with a basic bound on the vertical connection height:

\begin{lemma}
The cost minimizing choice of $r$ for $s$ will always have $r_y \leq s_y$.
\label{lemma:ry-less-than-sy}
\end{lemma}

\begin{proof}
For any $s$ choosing $r_{y} = s_{y}$ is superior to any $r_{y} > s_{y}$ as it is less expensive in both distance and wiring cost. Observe that if $r_y \neq s_y$:

\[\sqrt{(r_{x} - s_{x})^2 + (r_{y} - s_{y})^2} > \sqrt{(r_{x} - s_{x})^2}\]

\noindent So the wiring cost when $r_{y} = s_{y}$ is cheaper. If $r_{y} > s_{y}$ the following also holds:

\[r_{y} + \sqrt{(r_{x} - s_{x})^2 + (r_{y} - s_{y})^2} > s_{y} + \sqrt{(r_{x} - s_{x})^2}\]

So the distance cost is also cheaper for $r_{y} = s_{y}$. Hence, choosing an $r$ such that $r_{y} = s_{y}$ will always be cheaper than choosing an $r$ such that $r_{y} > s_{y}$ for any feeder, proving the lemma.
\end{proof}

Having established the lemma we will approach the problem of computing the optimal $r$ for a single feeder. We define the individual feeder cost function $c(s, r_y)$ for connecting $s$ to point $(0, r_y)$ on the trunk:
\[c(s, r_y) = \sqrt{s_x^2 + (r_y - s_y)^2} + (1 - \alpha)r_y\]

Ignoring the case where $s_{x} = 0$, the second derivative $c''(s, r_y)$ is positive for all $r_y$.\footnote{When $s_{x} = 0$ we can simply extend the trunk to $s$.} By setting the first derivative $c'(s, r_y) = 0$ and (via Lemma~\ref{lemma:ry-less-than-sy}) rejecting extraneous roots that place $r_{y} > s_{y}$, we obtain the unique cost-minimizing connection point (See Appendix~\ref{sec:derivation-f-s} for the complete derivation):

\[r_y = s_y - \frac{|s_x|\sqrt{-\alpha(\alpha - 1)^2(\alpha - 2)}}{-\alpha^2 + 2\alpha}\]

Because this optimal $r_y$ value is uniquely determined by $s$ and $\alpha$, we define the connection function:
\[f(s) = s_y - \frac{|s_x|\sqrt{-\alpha(\alpha - 1)^2(\alpha - 2)}}{-\alpha^2 + 2\alpha}\]

While $f(s)$ gives the theoretical unconstrained minimum, $f(s)$ can yield negative values. Because physical connections to the trunk must satisfy $r_y \geq 0$, we resolve this constraint with the following lemma:

\begin{lemma}
If $f(s) < 0$, the choice of $r_y \in [0, \infty)$ that minimizes $c(s, r_y)$ is $0$.
\label{lemma:clip-negative-f(s)}
\end{lemma}

\begin{proof}
For any fixed $s$ (with $s_x \neq 0$ and $0 < \alpha \leq 1$), $c'(s, r_y)$ is a strictly increasing function of $r_y$ as $c''(s,r_y)$ is positive. As $c'(s,f(s)) = 0$, and $c'$ is strictly increasing, $c(s, r_y)$ is strictly increasing for all $r_y > f(s)$. Hence, if we are restricted to choosing $r_y \geq 0$ and $f(s) < 0$ the lowest cost choice of $r_y$ will be the one closest to $f(s)$ - which is $0$ if $f(s)$ is negative, proving the lemma.
\end{proof}

By Lemma~\ref{lemma:clip-negative-f(s)} and the fact that $f(s)$ gives the choice of $r_y$ that minimizes $c(s,r_y)$ for a given $s$, the following function will always produce the cost minimizing $r_y$ for connecting $s$ to the trunk if the trunk extends to $f(s)$:

\[ f^*(s) = \begin{cases}  
      0 & f(s)\leq 0, \\
      f(s) & f(s) > 0.
   \end{cases}
\]

Geometrically and economically, $f^*(s)$ is feeder $s$'s ideal threshold height on an uncharged vertical axis: extending the trunk above $f^*(s)$ no longer improves this feeder's individual trade-off. Once feeders share a trunk of finite length $L$, $f^*(s)$ becomes the benchmark against which $L$ either caps feeder $s$'s connection height or allows $s$ to connect at its threshold.

\section{Defining $C$ in terms of $L$}

We now return to the joint objective with the shared trunk cost $\alpha L$ included, where each feeder $s_i \in S$ connects to a point $r_i = (0, r_{i,y})$ with $0 \leq r_{i,y} \leq L$:

\[C = \alpha L + \sum_{(s_i, r_i) \in S'} \left((1 - \alpha)d(s_i, r_i) + \alpha l(s_i, r_i)\right)\]

We will begin by applying our knowledge of $f^*(s)$:

\begin{lemma}
If $C$ is minimized for a given $L$, then for all $s \in S$, if $L > f^*(s)$, then $s$ is connected to $f^*(s)$.
\label{lemma:enough-L-connect-to-f(s)}
\end{lemma}

\begin{proof}
If $L > f^*(s)$ then $s$ can be connected to $f^*(s)$. As shown above, $f^*(s)$ is the lowest cost connection for $s$. Hence, connecting $s$ to $f^*(s)$ minimizes the cost of connecting $s$ to the trunk. 
\end{proof}

\begin{lemma}
If $C$ is minimized for a given $L$, then for all $s \in S$, if $L \leq f^*(s)$, then $s$ is connected to $L$.
\label{lemma:not-enough-L-connect-to-top}
\end{lemma}

\begin{proof}
Fix $s \in S$ with $L \leq f^*(s)$ (for $s_x \neq 0$ and $0 < \alpha \leq 1$). Any feasible connection height satisfies $0 \leq r_y \leq L \leq f^*(s)$. Because $c''(s, r_y) > 0$, $c'(s, r_y)$ is strictly increasing in $r_y$, and since $c'(s, f^*(s)) \geq 0$ at the threshold, we have $c'(s, r_y) < 0$ for $r_y < f^*(s)$. Thus $c(s, r_y)$ is strictly decreasing on $[0, L]$, so its minimum over $[0, L]$ is achieved at the upper endpoint $r_y = L$. Since $s$ was arbitrary, this holds for all such feeders.
\end{proof}

With Lemmas~\ref{lemma:enough-L-connect-to-f(s)} and~\ref{lemma:not-enough-L-connect-to-top}, we will define $c^*$, a function that gives the cost of connecting $s$ to the trunk for a given $L$:

\[ c^*(s) = \begin{cases}  
      c(s, f^*(s)) & f^*(s) < L \\
      c(s, L) & f^*(s)\geq L \\
   \end{cases}
\]

By Lemmas~\ref{lemma:enough-L-connect-to-f(s)} and~\ref{lemma:not-enough-L-connect-to-top}, each feeder $s$ either connects at its threshold $f^*(s)$ (when $L > f^*(s)$) or is capped by the shared trunk length $L$ (when $L \leq f^*(s)$) -- that is, at $\min\paren{f^*(s), L}$. Thus, minimizing $C$ over feeder connections reduces to minimizing the following function of $L$:

\[C^*(L) = \alpha L + \sum_{s \in S} c^*(s)\]

\section{Using Binary Search to Minimize $C$}

We will take derivatives of $C^*$ with respect to $L$ with the aim of finding the global minimum:

\noindent
\begin{minipage}{0.48\linewidth}
\[C^{*'}(L) = \alpha + \sum_{s \in S} c^{*'}(s)\]
\end{minipage}%
\hfill
\begin{minipage}{0.48\linewidth}
\[C^{*''}(L) = \sum_{s \in S} c^{*''}(s)\]
\end{minipage}
\vspace{3mm}
Where:

\noindent
\begin{minipage}{0.48\linewidth}
\[ c^{*'}(s) = \begin{cases}   
      0 & f^*(s) \leq L \\
      c'(s, L) & f^*(s) > L 
\end{cases}
\]
\end{minipage}%
\hfill
\begin{minipage}{0.48\linewidth}
\[ 
c^{*''}(s) = \begin{cases}   
      0 & f^*(s) \leq L \\
      c''(s, L) & f^*(s) > L 
\end{cases}
\]
\end{minipage}
\vspace{3mm}
And:\\
\noindent
\begin{minipage}{0.48\linewidth}
\[c' = \frac{L - s_{y}}{\sqrt{s_{x}^2 + (L - s_{y})^2}} + (1 - \alpha)\]
\end{minipage}%
\hfill
\begin{minipage}{0.48\linewidth}
\[c'' = \frac{s_{x}^2}{(s_{x}^2 + (L - s_{y})^2)^{\frac{3}{2}}}\]
\end{minipage}
\vspace{3mm}

It will be helpful for us to evaluate $C^*$ on intervals where it is differentiable. $C^*$ may fail to be differentiable only at points $L$ where $L = f^*(s)$ for some $s \in S$. With this in mind, it makes sense to index $S = \{s_1, \dots, s_n\}$ so that if $f^*(s_i) < f^*(s_j)$, then $i < j$ (if $f^*(s_i) = f^*(s_j)$ their relative order does not matter). Between consecutive distinct thresholds---that is, on open intervals $(f^*(s_i), f^*(s_{i+1}))$ with $f^*(s_i) < f^*(s_{i+1})$---$C^*$ is smooth and continuously differentiable.

$C^{*''}$ is positive on an open sub-interval whenever at least one feeder with $f^*(s) > L$ has $s_x \neq 0$ (and $0 < \alpha \leq 1$).\footnote{When $s_x = 0$ for a feeder, the trunk already passes through its $x$-coordinate along the vertical axis.} Because $C^{*''} > 0$ implies $C^{*'}$ is strictly increasing on that interval, $C^{*'}$ has at most one root ($0$ or $1$ real root) on $[a,b]$. If $C^{*'}$ has no real roots on $[a,b]$, then the minimum of $C^*$ on $[a,b]$ occurs at either $a$ or $b$. If $C^{*'}$ has one root $r \in [a,b]$, it is a local minimum of $C^*$. Furthermore, because $C^{*'}$ is strictly increasing over $[a, b]$, for any $\ell \in [a,b]$ (when $C^{*'}(r) = 0$):

\noindent
\begin{minipage}{0.48\linewidth}
\[\ell < r \implies C^{*'}(\ell) < 0\]
\end{minipage}%
\hfill
\begin{minipage}{0.48\linewidth}
\[\ell > r \implies C^{*'}(\ell) > 0\]
\end{minipage}%

\vspace{5mm}
Because the feeder thresholds $f^*(s)$ partition the trunk domain into structured intervals with monotone derivatives, even when exact roots of $C^{*'}$ are hard to find, we can exploit this piecewise structure to approximate the minimum of $C^*$ within each piece. This motivates the following algorithm:

\section{The Network Construction Algorithm}

\begin{figure}
	\centering
	\includegraphics[width=\columnwidth]{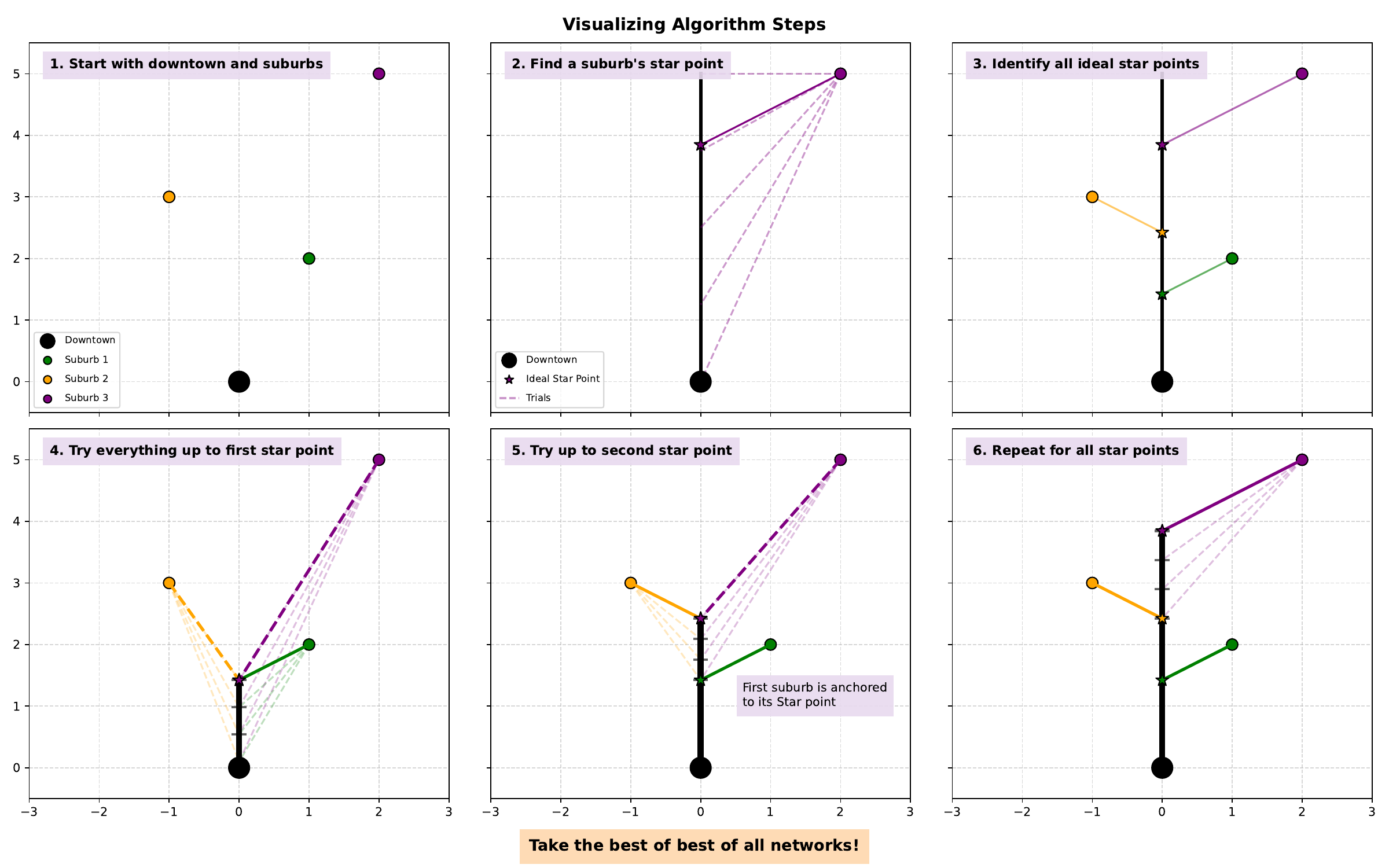}
	\caption{\textbf{The network construction algorithm.} The ideal connection point (threshold $f^*(s)$) is identified for each feeder (top row), then binary search across intervals ordered by these thresholds evaluates candidate trunk lengths, and the lowest-cost network is selected (bottom row)}
	\label{FIG:algorithm-steps}
\end{figure}

\begin{figure}
	\centering
	\includegraphics[width=\columnwidth]{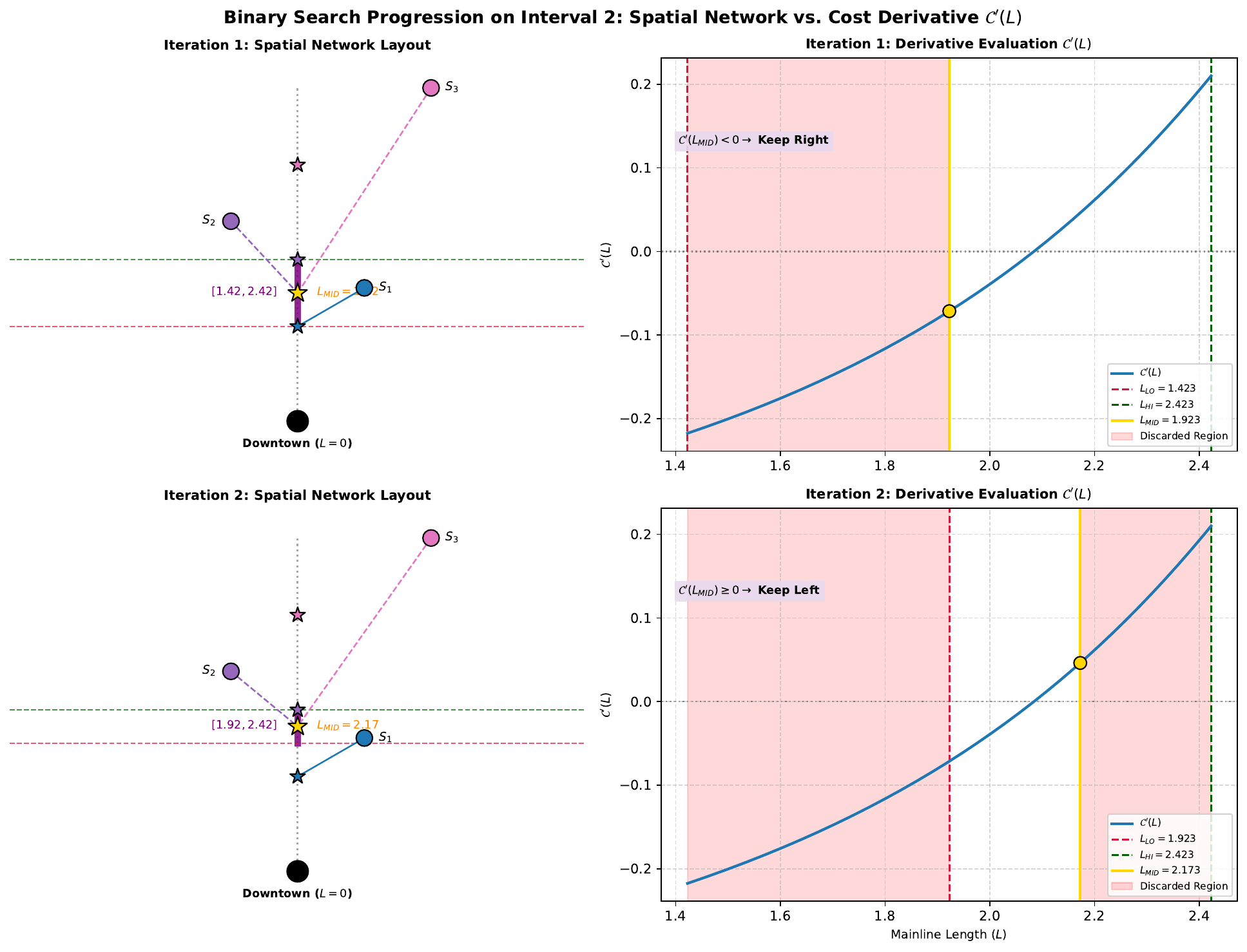}
	\caption{\textbf{Binary search within a threshold-bounded interval.} The sign of $C^{*'}$ at each midpoint determines which half is discarded until the $\epsilon$-tolerance stopping criterion is reached.}
	\label{FIG:binary-search}
\end{figure}

\begin{enumerate}
    \item \textbf{Input:} Feeders $S$, prioritization parameter $\alpha$, error tolerance $\epsilon$
    
    \item Calculate $f^*(s)$ for every $s \in S$. (Figure~\ref{FIG:algorithm-steps}, step 2)
    
    \item Initialize $MIN = C^*(0)$ and $L_m = 0$.

    \item If $\alpha = 0$, go to step 8.\footnote{When $\alpha = 0$, wiring cost has zero weight and travel distance is minimized by setting $L = 0$ (the star layout) and connecting each feeder directly to the hub; we handle this edge case explicitly because $f(s)$ was derived under the interior/positive-weight regime.}
    
    \item Compute the subset $S_0 = \{s \in S \mid s_x = 0\}$. If $S_0$ is non-empty, let $y_{\max} = \max_{s \in S_0} s_y$; if $C^*(y_{\max}) < MIN$, set $L_m = y_{\max}$ and $MIN = C^*(y_{\max})$. Remove $S_0$ from the active set by setting $S \gets S \setminus S_0$.\footnote{For feeders on the vertical axis ($s_x = 0$), increasing the trunk length by $\Delta y$ up to $s_y$ increases trunk cost by $\alpha \Delta y$ while decreasing that feeder's detour cost by the same amount. Thus, extending the trunk to $y_{\max} = \max_{s\in S_0}s_y$ cannot increase the total system cost, and we handle these feeders separately here because $c''$ was analyzed only for $s_x \neq 0$.}
    
    \item Sort $S$ such that, for $s_i, s_j \in S$, if $f^*(s_i) > f^*(s_j)$,  then $i > j$.
    
    \item Label the remaining feeders in $S$ as $\{s_1, s_2, \dots, s_m\}$ ($m = |S|$) in non-decreasing threshold order, so that if $f^*(s_i) < f^*(s_j)$, then $i < j$ (if $f^*(s_i) = f^*(s_j)$ their relative order does not matter).

    \item For the interval $(0, f^*(s_1)]$ (when $f^*(s_1) > 0$) and every interval $(f^*(s_i), f^*(s_{i+1})]$ where $f^*(s_i) < f^*(s_{i+1})$, perform binary search across these threshold-bounded intervals (Figure~\ref{FIG:binary-search}, with its interval repetition shown in Figure~\ref{FIG:algorithm-steps}, steps 4--6):
    
    \begin{enumerate}
        \item For the current interval $(a,b]$, initialize $LO = a$ and $HI = b$.
    
        \item Set $mid = \frac{LO + HI}{2}$.
        
        \item If $C^{*'}(mid) < 0$, set $LO = mid$ and go to step (e).
    
        \item If $C^{*'}(mid) > 0$, set $HI = mid$ and go to step (e).
    
        \item If $C^{*'}(mid) = 0$ or $2|S|(HI - LO) \leq \epsilon$, go to step (f); otherwise go to step (b).
    
        \item Let $\mathcal{L} = \{mid, b\}$ (or $\{a, mid, b\}$ if $a = 0$), and let $L_{\text{cand}} = \arg\min_{L \in \mathcal{L}} C^*(L)$. If $C^*(L_{\text{cand}}) < MIN$, set $MIN = C^*(L_{\text{cand}})$ and $L_m = L_{\text{cand}}$.
    \end{enumerate}
    
    \item Connect every feeder $s$ (including any in $S_0$) to $\min\left(f^*(s), L_m\right)$. The resulting cost is $MIN$ (within $\epsilon$ of the minimum of $C^*$).
\end{enumerate}

\section{Proof of Efficiency}
The algorithm produces a system with a cost within an error tolerance $\epsilon$ of the global minimum in $O\bigl(|S|\log\bigl(\frac{|S| y_{\max}}{\epsilon}\bigr)\bigr)$ time, where $y_{\max} = \max_{s \in S} s_y$. Intuitively, sorting the feeders by their thresholds $f^*(s)$ takes $O(|S|\log|S|)$ time, yielding at most $O(|S|)$ intervals where binary search takes $O\bigl(\log\bigl(\frac{|S| y_{\max}}{\epsilon}\bigr)\bigr)$ steps per interval. Together, this gives $O\bigl(|S|\log|S| + |S|\log\bigl(\frac{|S| y_{\max}}{\epsilon}\bigr)\bigr) = O\bigl(|S|\log\bigl(\frac{|S|^2 y_{\max}}{\epsilon}\bigr)\bigr)$ time, which simplifies to $O\bigl(|S|\log\bigl(\frac{|S| y_{\max}}{\epsilon}\bigr)\bigr)$ whenever $\frac{y_{\max}}{\epsilon} \geq 1$; see Appendix~\ref{sec:proof-of-efficiency} for the full proof. To confirm this, we tested the algorithm on several randomly generated inputs with a fixed coordinate scale and error tolerance; we observe a linearithmic scaling as the number of feeders increased (Figure~\ref{FIG:runtime-analysis}A).


\subsection{Comparing Brute Force to Analytical}
\begin{figure}
    \centering
    \subfigure[]{\includegraphics[width=\columnwidth]{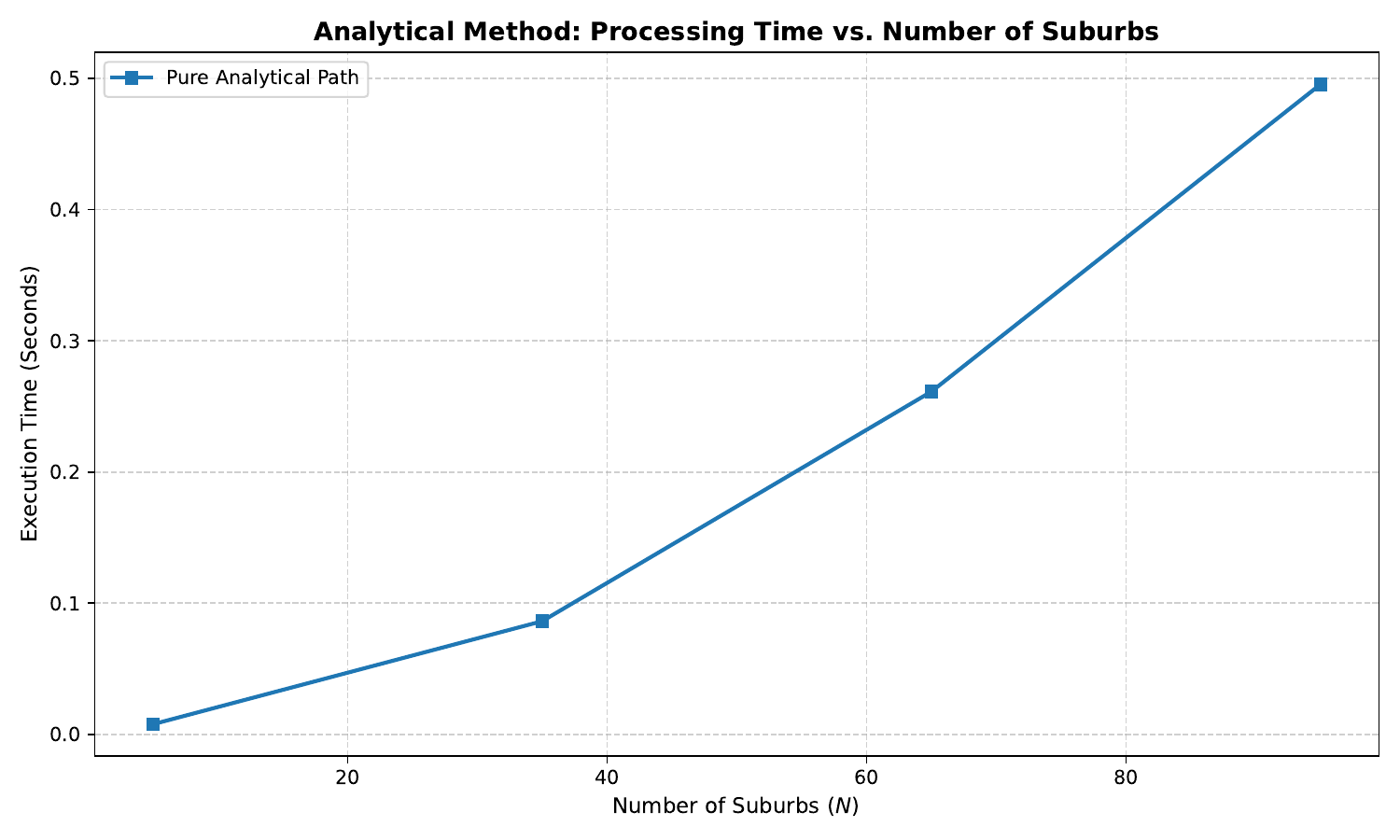}} 
    \subfigure[]{\includegraphics[width=\columnwidth]{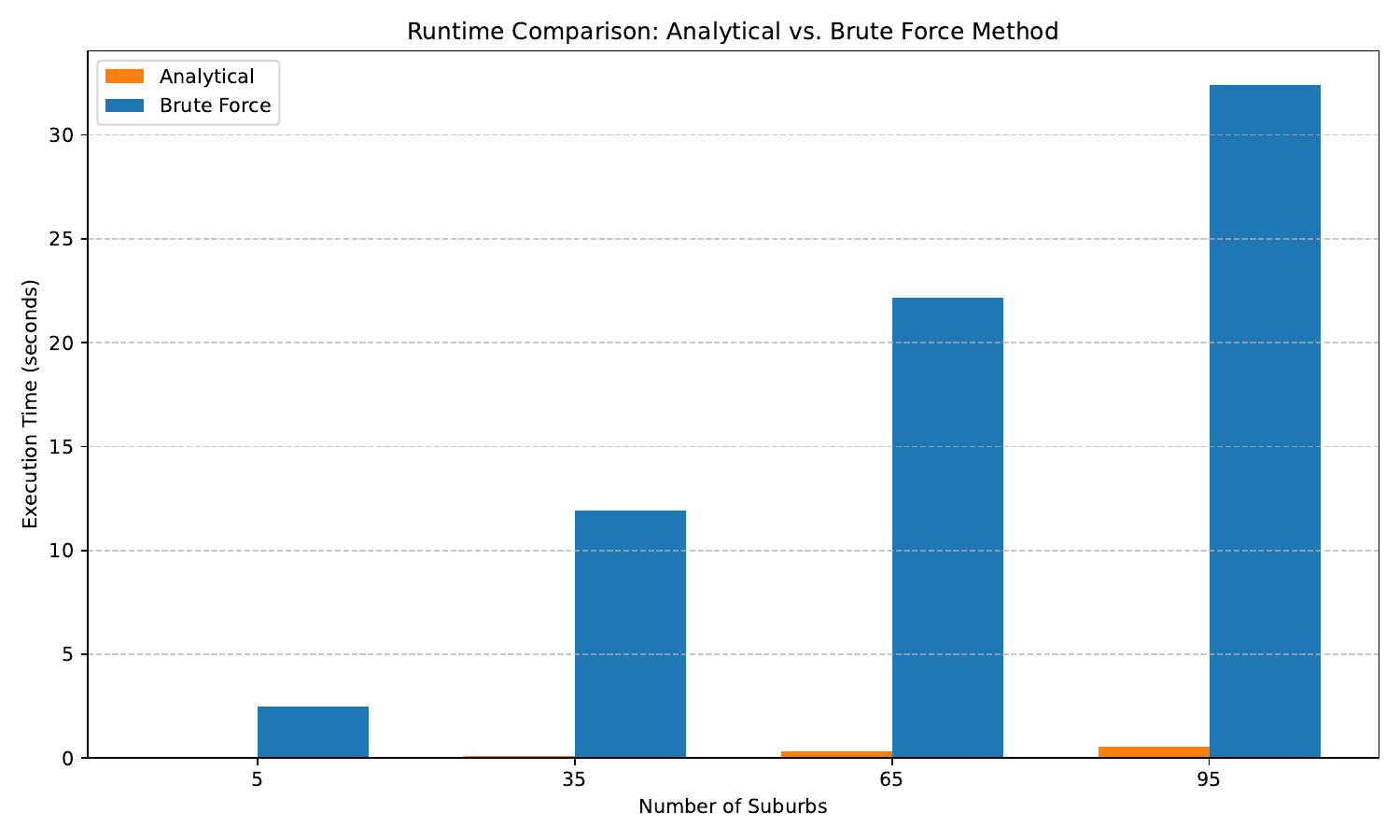}}
    \caption{\textbf{Empirical runtime analysis.} (A) Execution time of the analytical method as the number of feeders $|S|$ increases, showing linearithmic scaling on randomized inputs. (B) Runtime of the analytical method versus brute-force grid search.}
    \label{FIG:runtime-analysis}
\end{figure}

To evaluate the operational efficiency of the proposed network optimization strategy, the analytical calculus-based model was benchmarked against a traditional brute-force search across a varying number of feeders. While both methods successfully converge on the optimal trunk length ($L$) and global network cost minimum, their computational scalability differs drastically. The brute-force approach relies on dense interval discretization, evaluating network configurations at fixed step increments over $L$, which introduces trade-offs between execution speed and grid precision. In contrast, the analytical method leverages continuous derivative analysis ($C^{*'}(L)$) combined with a targeted binary search across critical interval boundaries defined by individual feeder connection heights. The analytical framework drastically reduces processing overhead, achieving much faster execution times than the brute-force method (Figure~\ref{FIG:runtime-analysis}B).

\section{Discussion}
We formulate a stylized trunk-and-feeder network design problem motivated by transport and spatial distribution systems, balancing infrastructure construction cost against travel distance to a central hub. By framing the trade-off through Pareto efficiency, we characterize how cost-sharing across feeders governs optimal trunk construction: when feeders act independently or the trunk cost is not shared across multiple connections, the problem collapses to a direct hub-and-spoke star network ($L^* = 0$), whereas cost-sharing along a common trunk can make interior solutions ($L^* > 0$) advantageous. Exploiting the piecewise structure of the resulting cost function $C^*(L)$ and its derivative allows us to isolate candidate intervals and locate an $\epsilon$-approximate solution in $O(|S| \log(|S|y_{\max}/\epsilon))$ time, or $O(n \log n)$ for fixed coordinate scale and tolerance.

Several modeling assumptions point to natural extensions. First, we restrict the shared trunk to a vertical segment; while this captures stylized corridors and was originally inspired by comparative studies of branching architectures such as plant root systems~\citep{chandrasekhar2022mathematical}, future work could consider piecewise-linear or general curved trunk geometries. Second, our model treats trunk and feeder segments uniformly with linear Euclidean distance costs, whereas physical networks often exhibit asymmetric or nonlinear cost scaling across trunk and access links, as well as operational factors such as capacity limits, congestion, and transfer penalties. Finally, while scalarization via $\alpha \in [0,1]$ provides a convenient way to trace trade-offs and reflect stakeholder weights, extending the framework to richer multi-objective settings with additional criteria or heterogeneous cost-sharing rules remains an open direction.

\section{Funding}
This research did not receive any specific grant from funding agencies in the public, commercial, or not-for-profit sectors.

\section{Competing Interests}
The authors declare no competing interests.

\section{AI Statement}
Generative AI tools (Google Gemini, Anthropic Claude, and OpenAI ChatGPT) were used to assist with code generation and validation, data visualization, and drafting and editing the manuscript. All work has been subject to human review, and all authors take full responsibility for the contents of the paper.

\section{Acknowledgements}
We thank Dr. Saket Navlakha and Dr. Magdalena Julkowska, whose work on Pareto optimization in biological networks inspired much of this work.


\bibliographystyle{cas-model2-names}

\newpage
\bibliography{references}

\newpage
\section{Mathematical Appendix}
\subsection{Derivation of $f(s)$}
\label{sec:derivation-f-s}

Here we provide the step-by-step approach to the problem of computing the optimal $r$ for a single feeder. The cost of connecting $s$ to a point $r$ on the trunk is:

\[(1 - \alpha)d(s, r) + \alpha l(s, r)\]

\noindent We have:

\begin{align*}
    (1 - \alpha)d(s, r) + \alpha l(s, r) &= (1 - \alpha)\paren{\sqrt{(r_{x} - s_{x})^2 + (r_{y} - s_{y})^2} + r_{y}} + \alpha \sqrt{(r_{x} - s_{x})^2 + (r_{y} - s_{y})^2}\\
    &= \sqrt{(r_{x} - s_{x})^2 + (r_{y} - s_{y})^2} + (1 - \alpha)r_{y}
\end{align*}

\noindent Given that the trunk consists only of points on $(0,L)$, this is equivalent to: 

\[\sqrt{(0 - s_{x})^2 + (r_{y} - s_{y})^2} + (1 - \alpha)r_{y}\]

\noindent We will now define the cost function for an individual $s$ in terms of $s$ and $r_y$:

\[c(s, r_y)  = \sqrt{s_{x}^2 + (r_{y} - s_{y})^2} + (1 - \alpha)r_{y}\]

\noindent Taking derivatives of $c$ with respect to $r_{y}$ gives:

\begin{gather*}
    c' = \frac{r_{y} - s_{y}}{\sqrt{s_{x}^2 + (r_{y} - s_{y})^2}} + (1 - \alpha)\\
    c'' = \frac{s_{x}^2}{(s_{x}^2 + (r_{y} - s_{y})^2)^{\frac{3}{2}}}
\end{gather*}

\noindent Ignoring the case where $s_{x} = 0$, $c''$ is positive.\footnote{When $s_{x} = 0$ we can simply extend the trunk to $s$.} We will now find the root of $c'$ with the aim of finding a global minimum of $c$ when given $s$: 

\begin{gather*}
    0 = \frac{r_{y} - s_{y}}{\sqrt{s_{x}^2 + (r_{y} - s_{y})^2}} + (1 - \alpha)\\
    (1 - \alpha)^2 = \frac{(r_{y} - s_{y})^2}{s_{x}^2 + (r_{y} - s_{y})^2}\\
    (1 - \alpha)^2(s_{x}^2 + (r_{y} - s_{y})^2) = (r_{y} - s_{y})^2\\
    0 = (1 - \alpha)^2s_{x}^2 + (1 - \alpha)^2(r_{y} - s_{y})^2 - (r_{y} - s_{y})^2\\
    0 = (1 - \alpha)^2(r_{y}^2 -2s_{y}r_{y} + s_{y}^2) - (r_{y}^2 -2s_{y}r_{y} + s_{y}^2) + (1 - \alpha)^2s_{x}^2
\end{gather*}

\noindent Which is a quadratic in $r_{y}$ where:
\begin{align*}
    A &= (1 - \alpha)^2 -1 = \alpha^2 - 2\alpha\\
    B &= -2(1 - \alpha)^2s_{y} + 2s_{y} = s_{y}(-2\alpha^2 + 4\alpha)\\
    C &= (1 - \alpha)^2s_{y}^2 - s_{y}^2 + (1 - \alpha)^2s_{x}^2 = \alpha^2s_{y}^2 - 2\alpha s_{y}^2 + (1 - \alpha)^2s_{x}^2
\end{align*}

\noindent The discriminant of the quadratic is:

\begin{align*}
    &\bigl(s_{y}(-2\alpha^2 + 4\alpha)\bigr)^2 - 4(\alpha^2 - 2\alpha)\bigl(\alpha^2 s_{y}^2 - 2\alpha s_{y}^2 + (1 - \alpha)^2 s_{x}^2\bigr) \\
    &\quad = s_{y}^2(4\alpha^4 - 16\alpha^3 + 16\alpha^2) + (-4\alpha^2 + 8\alpha)\bigl(\alpha^2 s_{y}^2 - 2\alpha s_{y}^2 + (\alpha^2 - 2\alpha + 1)s_{x}^2\bigr) \\
    &\quad = s_{y}^2(4\alpha^4 - 16\alpha^3 + 16\alpha^2) + \bigl(-4\alpha^4 s_{y}^2 + 8\alpha^3 s_{y}^2 + (-4\alpha^4 + 8\alpha^3 - 4\alpha^2)s_{x}^2\bigr) \\
    &\qquad + \bigl(8\alpha^3 s_{y}^2 - 16\alpha^2 s_{y}^2 + (8\alpha^3 - 16\alpha^2 + 8\alpha)s_{x}^2\bigr) \\
    &\quad = (-4\alpha^4 + 8\alpha^3 - 4\alpha^2)s_{x}^2 + (8\alpha^3 - 16\alpha^2 + 8\alpha)s_{x}^2 \\
    &\quad = (-4\alpha^4 + 16\alpha^3 - 20\alpha^2 + 8\alpha)s_{x}^2 \\
    &\quad = -4\alpha(\alpha - 1)^2(\alpha - 2)s_{x}^2
\end{align*}

\noindent which is non-negative if $0 < \alpha \leq 1$.\footnote{We can ignore the case where $\alpha = 0$ as its solution is trivial - if $\alpha = 0$ there is no wiring cost so we minimize distance by connecting each feeder directly to the downtown hub.} So we will always have a root at one of the following points:

\begin{gather*}
    \frac{-s_{y}(-2\alpha^2 + 4\alpha) \pm \sqrt{-4\alpha(\alpha - 1)^2(\alpha - 2)s_{x}^2}}{2\alpha^2 - 4\alpha}\\
    s_{y} \pm \frac{|s_{x}|\sqrt{-\alpha(\alpha - 1)^2(\alpha - 2)}}{-\alpha^2 + 2\alpha}
\end{gather*}

\noindent In the process of solving for the root of $c'$ we added an extraneous solution. However, by Lemma~\ref{lemma:ry-less-than-sy}, we can eliminate any candidate for $r_y$ if $r_{y} > s_{y}$. Given that $c''$ is positive the global minimum of $c(s,r_y)$ for any given $s$ is: 

\[r_y = s_{y} - \frac{|s_{x}|\sqrt{-\alpha(\alpha - 1)^2(\alpha - 2)}}{-\alpha^2 + 2\alpha}\]

\noindent Given that this is such a useful value relating to $s$, we will define a new function:

\[f(s) = s_{y} - \frac{|s_{x}|\sqrt{-\alpha(\alpha - 1)^2(\alpha - 2)}}{-\alpha^2 + 2\alpha}\]

\subsection{Proof of Efficiency}
\label{sec:proof-of-efficiency}

\noindent We will now prove that the above algorithm constructs a subway system that has a cost that is within $\epsilon$ of the global minimum cost in linearithmic time. Before doing so, establishing the following lemma will be helpful:

\begin{lemma}
If $C^{*'}$ is continuous on $D = [a, a + \Delta]$ (with $\Delta \geq 0$) and $\alpha \in [0, 1]$, then for any $L_1, L_2 \in D$, $|C^*(L_1) - C^*(L_2)| \leq \Delta(-|S|\alpha + \alpha + 2|S|)$.
\label{lemma:delta-bound}
\end{lemma}

\begin{proof}
Let $L_{\max} \in D$ maximize $|C^{*'}(L)|$ over $D$. By the Mean Value Theorem and $|L_1 - L_2| \leq \Delta$, we have:
\[\abs{C^*(L_1) - C^*(L_2)} \leq \Delta\abs{C^{*'}(L_{\max})} = \Delta\abs{\alpha + \sum_{s \in S} c^{*'}(s)} \leq \Delta\paren{\abs{\alpha} + \sum_{s \in S} \abs{c^{*'}(s)}}.\]

\noindent For any $s \in S$ with $f^*(s) > L_{\max}$ (while $c^{*'}(s) = 0$ when $f^*(s) \leq L_{\max}$, evaluated at $L = L_{\max}$):
\begin{align*}
    |c^{*'}(s)| &= \abs{\frac{L_{\max} - s_{y}}{\sqrt{s_{x}^2 + (L_{\max} - s_{y})^2}} + (1 - \alpha)} \\
    &\leq \abs{\frac{L_{\max} - s_{y}}{\sqrt{s_{x}^2 + (L_{\max} - s_{y})^2}}} + \abs{1 - \alpha} \\
    &\leq 1 + (1 - \alpha) = 2 - \alpha,
\end{align*}
since $\sqrt{s_x^2 + (L_{\max} - s_y)^2} \geq \abs{L_{\max} - s_y}$ and $\alpha \in [0, 1]$. Substituting this bound gives:
\[\abs{C^*(L_1) - C^*(L_2)} \leq \Delta\paren{\abs{\alpha} + \sum_{s \in S} \abs{c^{*'}(s)}} \leq \Delta(\alpha + |S|(2 - \alpha)) = \Delta(-|S|\alpha + \alpha + 2|S|),\]
which completes the proof.
\end{proof}

\subsubsection{Relating Runtime to Error}

\begin{proposition}
For any error tolerance $\epsilon > 0$, the algorithm produces a network with cost at most $\epsilon$ above the global minimum of $C^*$ in $O\bigl(|S|\log\bigl(\frac{|S|y_{\max}}{\epsilon}\bigr)\bigr)$ time, where $y_{\max} = \max_{s \in S} s_y$.
\end{proposition}

\begin{proof}
Suppose $L_D$ is the length of the trunk that minimizes the cost of the subway system out of all choices of $L$ in the domain $D = [a,a + \Delta]$. If the algorithm chooses an $L$ in $D$ as the length of the trunk - then Lemma~\ref{lemma:delta-bound} implies that $C^*(L) - C^*(L_D)$ is bounded above by $\Delta(-|S|\alpha + \alpha + 2|S|)$. So if:

\[\epsilon \geq \Delta(-|S|\alpha + \alpha + 2|S|)\]

Then the algorithm has chosen an $L$ such that $C^*(L) - C^*(L_D) \leq \epsilon$. Assuming $\alpha \in [0, 1]$ and there is at least one feeder (so $|S| \geq 1$ and $\alpha - |S|\alpha \leq 0$), this inequality holds whenever:

\[\epsilon \geq 2|S|\Delta\]

When the algorithm is given a domain - it uses a binary search method to repeatedly cut that domain in half in such a way that the optimal choice for $L$ always remains in the domain. So if the algorithm is given a domain of length $I$ - the length of the domain on the $k$th division will be $\Delta = \frac{1}{2^k}I$. Plugging this into the above inequality gives:

\begin{gather*}
    \epsilon \geq \frac{1}{2^k}I(2|S|)\\
    2^k\geq \frac{2I|S|}{\epsilon}\\
    k\geq \log_2{\paren{\frac{2I|S|}{\epsilon }}}
\end{gather*}

So if the above inequality holds, we will have found an $L$ such that 

\[C^*(L) - C^*(L_D) \leq \epsilon\] 

holds after cutting $D$ in half $k$ times. By Lemma~\ref{lemma:ry-less-than-sy}, we will never connect a feeder $s$ to a point on the trunk greater than $s_y$. Thus, for any interval the algorithm processes, the initial width $I$ is bounded above by the maximum value of $s_y$. Hence, the maximum number of halvings needed to reach a sub-interval width $\Delta = HI - LO$ satisfying $\epsilon \geq 2|S|\Delta$ (and thus $C^*(L) - C^*(L_D) \leq \epsilon$) on any interval is:

\[\left\lceil\log_2\left(\frac{2|S|y_{\max}}{\epsilon}\right)\right\rceil\]

Because the algorithm searches at most $|S|$ intervals and the global minimum lies in one of them, it returns a solution within $\epsilon$ of optimal in $O\bigl(|S|\log\bigl(\frac{|S|y_{\max}}{\epsilon}\bigr)\bigr)$ time.
\end{proof}

\end{document}